%% file: main.tex
\documentclass[11pt]{article}

\usepackage[margin=1in]{geometry}
\usepackage{amsmath,amssymb,amsthm,mathtools}
\usepackage{algorithm}
\usepackage{algpseudocode}
\usepackage{microtype}
\usepackage{enumitem}
\usepackage[colorlinks=true,linkcolor=blue,citecolor=blue,urlcolor=blue]{hyperref}\usepackage{xcolor}
\usepackage{amsthm}
\usepackage{cleveref}
\usepackage{aliascnt}
\usepackage{bbm}
\usepackage{url}
\usepackage{bm}
\usepackage{comment}
\usepackage[sort&compress,round]{natbib}
\usepackage[titletoc]{appendix}
\usepackage[nottoc]{tocbibind}
\usepackage{placeins}
\usepackage{tikz}
\allowdisplaybreaks

\newtheorem{theorem}{Theorem}[section]

\newaliascnt{lemma}{theorem}
\newtheorem{lemma}[lemma]{Lemma}
\aliascntresetthe{lemma}
\crefname{theorem}{theorem}{theorems}
\Crefname{theorem}{Theorem}{Theorems}
\crefname{lemma}{lemma}{lemmas}
\Crefname{lemma}{Lemma}{Lemmas}

\newaliascnt{fact}{theorem}

\aliascntresetthe{fact}
\crefname{fact}{fact}{facts}
\Crefname{fact}{Fact}{Facts}

\newaliascnt{corollary}{theorem}

\aliascntresetthe{corollary}
\crefname{corollary}{corollary}{corollaries}
\Crefname{corollary}{Corollary}{Corollaries}

\newtheorem{informaltheorem}{Informal Theorem}
\crefname{informaltheorem}{informal theorem}{informal theorems}
\Crefname{informaltheorem}{Informal Theorem}{Informal Theorems}

\newtheorem{claim}[theorem]{Claim}
\crefname{claim}{claim}{claims}
\Crefname{claim}{Claim}{Claims}

\usepackage{thmtools,thm-restate}

\makeatletter
\newcommand{\citeinorder}[1]{%
  \begingroup
  \def\NAT@sort{0}%
  \def\NAT@cmprs{0}%
  \cite{#1}%
  \endgroup
}
\makeatother

\newcommand{\opt}{\mathrm{Opt}}
\newcommand{\metric}{\mathbbm{Y}}
\newcommand{\dist}{\mathcal{D}}
\newcommand{\rates}{\boldsymbol{\mu}}
\newcommand{\instance}{\mathrm{I}}

\title{The Competitive Ratio of Stochastic $k$-Server}
\author{
Dimitris Christou\smallskip  \\\medskip christou@cs.utexas.edu \\ UT Austin
}

\date{}

\begin{document}

\maketitle
\thispagestyle{empty}
\begin{abstract}
We study the stochastic $k$-server problem on arbitrary metric spaces, where requests are drawn independently from a fixed, known distribution. We show that a simple policy that places servers at optimal weighted $k$-median centers and serves each request by a round trip from its nearest center is $O(\log k)$-competitive against the offline optimum. This matches the $\Omega(\log k)$ lower bound for stochastic caching, settling the competitive ratio of stochastic $k$-server in the i.i.d.\ setting at $\Theta(\log k)$. It also improves upon the $\Theta(\log^2 k)$ competitive ratio in the standard adversarial model, showing that stochasticity enables both simpler algorithms and stronger performance guarantees.
\end{abstract}

\input{introduction}

\input{preliminaries}
\input{proof}

\input{drop_cost}

\input{occupancy_radius}

\newpage
\input{further_related}

\section{Declaration of AI Usage} \label{sec:disclosure}
Initial iterations toward an \(O(\log k)\)-competitive algorithm for stochastic \(k\)-server were developed through the author’s interactions with ChatGPT 6.2 Astra. The author directed this exploration by suggesting the continuous-time formulation, a direct comparison between the median objective and the offline optimum, and the use of the occupancy vector $\boldsymbol{y}$ as a means of rounding the offline optimum. The author also directed the organization and final construction to simplify the exposition and improve the final constant. The author has verified the correctness of the construction and its proofs and takes full responsibility for the contents.

\newpage
\bibliographystyle{plainnat}
\bibliography{references}
\end{document}

%% file: introduction.tex
\section{Introduction}

The $k$-server problem, introduced by~\cite{ManasseMcGeochSleator1990}, is a cornerstone problem in online algorithms and competitive analysis. An algorithm maintains $k$ servers in a metric space and receives a sequence of requests, each specifying a point that must be visited by a server. Each request must be served before seeing the next one, and the objective is to minimize the total distance traveled. The performance of an online algorithm is compared with an offline optimum that knows the entire request sequence in advance, with the corresponding ratio called the \textit{competitive ratio}.

Since its inception, the $k$-server problem has motivated two longstanding conjectures: the deterministic $k$-server conjecture, asserting that a competitive ratio of $k$ is achievable on every metric space, and its randomized counterpart, conjecturing a ratio of $O(\log k)$. The corresponding lower bounds of $k$ and $\Omega(\log k)$ already hold for the paging problem, which is the uniform-metric special case of $k$-server ~\citep{SleatorTarjan1985,FiatEtAl1991}. Upper bounds on general metrics proved substantially harder. \cite{KoutsoupiasPapadimitriou1995}
showed that the work function algorithm is $(2k-1)$-competitive; recently,~\cite{CoesterKoutsoupiasZbysinski2026} established its $k$-competitiveness, resolving the deterministic conjecture. The randomized conjecture, however, was refuted by \cite{BubeckCoesterRabani2023}, who proved an $\Omega(\log^2 k)$ lower bound. The matching upper bound has been recently claimed by~\cite{OpenAIKServer2026}, settling the optimal randomized competitive ratio against an oblivious adversary at $\Theta(\log^2 k)$ in the worst case over metric spaces and request sequences.

In this work, we study the problem under stochastic requests. Stochastic variants of $k$-server have been considered in several
settings~\citep{CogillLall2006,AnagnostopoulosEtAl2010,DehghaniEtAl2017,AdigaEtAl2018}. In this work, we focus on the i.i.d.  model: at each time step, the requested point is drawn independently from a fixed distribution $\dist$ over the metric space, and this distribution is known to the algorithm. Our benchmark remains the offline optimum for the realized request sequence, with both costs averaged over the random requests. The adversarial $O(\log^2 k)$ upper bound immediately applies in this setting. Meanwhile, the classical $\Omega(\log k)$ lower bound for paging already holds for uniform i.i.d.  requests~\citep{Yao1977,FiatEtAl1991,KumarEtAl2026}. Combined, these results pose a natural question:

\begin{center}
    \emph{Can we leverage stochasticity to obtain an
    $O(\log k)$-competitive algorithm for $k$-server?}
\end{center}

Such an improvement is not automatic. In paging, for example, the optimal competitive ratio
remains $\Theta(\log k)$ even under i.i.d.\ requests. Thus,
stochasticity does not improve the asymptotic ratio in this special
case, and it is conceivable that the $\Omega(\log^2 k)$ barrier
persists on general metrics. We show that this is not the case, by answering the above question in the affirmative:

\begin{informaltheorem}\label{informal}
    For every finite metric space $\metric$ and every request
    distribution $\dist$, stochastic $k$-server admits a
    $(2+o(1))\log k$-competitive online algorithm.
    Furthermore, for every constant $\epsilon>0$, there is a
    polynomial-time
    $(3.472+\epsilon+o(1))\log k$-competitive online algorithm.
\end{informaltheorem}

Here, $\log(\cdot)$ denotes the natural logarithm, and the $o(1)$ terms vanish as $k\to\infty$. The guarantees allow the usual additive cost independent of the request horizon, and their competitive ratios are independent of the number of points in the metric. Together with the paging lower bound, this settles the competitive ratio of stochastic $k$-server with i.i.d.\ requests at
$\Theta(\log k)$. Furthermore, the information theoretic lower bound for stochastic $k$-server is $H_k:=\sum_{i=1}^k (1/i)$ \citep{FiatEtAl1991}, so both constants are near-optimal.

\subsection*{Fixed-Center Policies}
The space of online algorithms we explore is particularly simple. A \emph{fixed-center policy} chooses $k$ centers and places one server at each center. It then serves every request by moving the server from the nearest center to the requested point and then returning it to that center.  Therefore, if $C$ denotes the set of centers defining such a policy (with $|C|=k$), its expected cost per request is precisely 
\[\sum_{x\in V}\Pr_{X\sim\dist}[X=x]\cdot 2d(x,C),\]
where $d(i,S)$ denotes the closest distance of a point $i\in V$ to its closest neighbor on the set $S\subseteq V$. Optimizing over fixed-center policies is also simple: the best choice of centers minimizes the expected distance from a random request to its nearest center, and therefore corresponds to the set of centers
\begin{equation}\label{eq:optimize}
    C^\star\in \operatorname*{arg\,min}_{C\subseteq V: |C|=k}\sum_{x\in V}\Pr_{X\sim\dist}[X=x]\cdot d(x,C).
\end{equation}

\cite{CogillLall2006} first considered this class of algorithms and showed that the best fixed-center policy is within a factor of two of the optimal online policy, as well as a lower bound of $2H_k$ on the competitive ratio of fixed-center policies. What remained unresolved was its performance relative to the clairvoyant offline optimum. Our contribution is to establish this comparison: \textbf{we relate the optimal weighted $k$-median objective in \eqref{eq:optimize} to the expected cost of the offline optimum}, establishing an upper bound of $(1+o(1))\log k$. From our previous discussion, this immediately implies the first statement of \Cref{informal}, as well as a tight characterization on the competitive ratio of fixed-center policies up to the $o(1)$ term.

Finally, the optimization problem in \eqref{eq:optimize} corresponds to solving the  weighted $k$-median problem, which is NP hard~\citep{KarivHakimi1979}. However, any set of $k$-centers that are a $\rho$-approximation to this objective immediately gives us a $(2\rho + o(1))\log k$-competitive fixed-center policy. The second item of \Cref{informal} uses the efficient $(1+2/e+\epsilon)$-approximation recently claimed by \cite{OpenAIKMedian2026} coupled with the surplus-removal reduction of
\cite{LiSvensson2016}, since $2(1+2/e)\le 3.472$. Alternatively, one can use a different weighted $k$-median algorithm, such as the ones in \citep{CharikarEtAl2002,JainVazirani2001,AryaEtAl2004,JainEtAl2003}, to obtain a (slightly worse) low-constant efficient logarithmic approximation.

\subsection*{Roadmap} 
We give the definition of stochastic $k$-server and the formal statement that we prove in \Cref{sec:preliminaries}. We establish the main proof skeleton and key intuition in \Cref{sec:proof}. The two key technical ingredients that we require are separately established in \Cref{sec:occupancy_radius,sec:drop_cost}. Further related work is discussed in \Cref{sec:further-related}. Our use of AI is disclosed in \Cref{sec:disclosure}.

%% file: preliminaries.tex
\section{Preliminaries}\label{sec:preliminaries}

Let $\metric=(V,d)$ be any finite metric space with $n:=|V|\ge 2$ points, and fix any number of servers $k\in\{1,2,\ldots, n-1\}$. We write $\Delta:=\max_{i,j\in V}d(i,j)$ for the diameter of the metric space and $d(i,S):=\min_{j\in S}d(i,j)$ to denote the minimum distance between a site $i\in V$ and a set of sites $S\subseteq V$. All policies start from the same fixed configuration of $k$ servers.

\subsection*{From discrete to continuous time}
For convenience, we work in continuous time. Each point $i\in V$ receives requests according to an independent Poisson process of known rate $\mu_i\ge 0$, and we write $\rates:=(\mu_i)_{i\in V}$. Let $\Lambda:=\sum_{i\in V}\mu_i$. By the memorylessness property, interleaving these sequences produces a Poisson process of rate $\Lambda$ whose successive requested points are independent samples from a static distribution $\dist$ with mass function
\[
    \Pr_{X\sim\dist}[X=i]=\frac{\mu_i}{\Lambda}\quad\forall i\in V.
\]
Moreover, these requested points are independent of the arrival times. Conversely, any request distribution $\dist$ is obtained by setting $\mu_i=\Lambda\Pr_{X\sim\dist}[X=i]$ for any $\Lambda>0$. Thus, the two models generate the same distribution over request sequences after discarding timestamps. Since movement is instantaneous and costs only the distance traveled, the timestamps do not affect the offline optimum for a given request sequence; standard techniques can be used to transfer competitive ratio guarantees from one setting to the other; see, for example, \citep{ChawlaChristou2026}.

\subsection*{Comparing cost rates between online and offline policies}
For a fixed horizon $T>0$, let $\dist_T$ denote the distribution over instances obtained by retaining all Poisson requests across all points that arrive in $[0,T]$. For a realized instance $\instance$, let $\opt(\instance)$ be the minimum total movement cost of
serving its requests in order with $k$ servers, starting from the prescribed initial configuration and with full knowledge of the instance. We use
\[
    \mathrm{P}(\metric,\rates,k,T)
    :=
    \frac{\mathbb{E}_{\instance\sim\mathcal D_T}
    [\opt(\instance)]}{T}
\]
to denote the expected offline optimal cost per unit of time over the finite horizon $T$.

On the other hand, the cost rate (that is, the average expected cost per unit of time) for the optimal fixed-center policy is equal to twice the following quantity:
\[
    \mathrm{M}(\metric,\rates,k)
    :=
    \min_{\substack{H\subseteq V: |H|=k}}
    \sum_{i\in V}\mu_i d(i,H),
\]

Following our discussion from the introduction, \Cref{informal} automatically follows from previous work once we establish that  
\[ \mathrm{M}(\metric,\rates,k)\le (1+o(1))\log k\cdot \mathrm{P}(\metric,\rates,k,T) + \big(\text{Horizon-independent term}\big)\]
for all $(\metric,\rates,k,T)$.

\subsection{Our Formal Result}

Our main contribution is the following comparison:

\begin{theorem}\label{thm:main}
    Fix any finite metric space $\metric=(V,d)$, any vector of arrival rates $\rates\in\mathbb R_{\ge 0}^{V}$, any number of servers $k\in\{1,2,\ldots, |V|-1\}$, and any horizon $T>0$. For every $\theta\in(0,\frac13)$, we have
    \[
        \mathrm{M}(\metric,\rates,k) \le C(\theta)\cdot\mathrm{P}(\metric,\rates,k,T) +\frac{B(\theta)}{T},
    \]
    where
        \[C(\theta):= \frac{192\ln(4/\theta)}{\theta^2} + \frac{\ln((k+1)/\theta)}{1-3\theta} \quad \;\;\text{,} \quad B(\theta):= \left(\frac{12n}{\theta}+\frac{3k\ln((k+1)/\theta)}{2(1-3\theta)}
        \right)\cdot\Delta.\]
\end{theorem}

\paragraph{Implications.}
Once \Cref{thm:main} is proven, \Cref{informal} follows immediately from our previous discussion. In particular, let $\mathrm{M}:=\mathrm{M}(\metric,\rates,k)$ and $\mathrm{P}:=\mathrm{P}(\metric,\rates,k,T)$. The expected offline optimal cost is exactly $\mathrm{P}T$, whereas the fixed-center policy at optimal weighted $k$-median centers has expected cost at most $2\mathrm{M}T+k\Delta$ (accounting for a re-positioning of the server configuration at time $t=0$). Therefore, \Cref{thm:main} gives
\[
    \mathbb E[\textsc{Alg}(\instance)]
    \le
    2C(\theta)\,\mathbb E[\opt(\instance)]
    +2B(\theta)+k\Delta.
\]
Since the additive term is independent of $T$, this policy is $2C(\theta)$-competitive. Therefore, to obtain \Cref{informal}, it suffices to pick $\theta\in (0,1/3)$ such that $C(\theta)=(1+o(1))\log k$. Indeed, write $L:=\log(k+1)$ and choose
\[
    \theta_k:=\min\left\{\frac14,L^{-1/4}\right\} \in (0,\frac13).
\]
As $k\to\infty$, we have $\theta_k=L^{-1/4}$, and hence
\begin{align*}
    \frac{192\ln(4/\theta_k)}{\theta_k^2}
    &=
    192\sqrt L\left(\ln 4+\frac14\ln L\right)
    =o(L),\\
    \frac{\ln((k+1)/\theta_k)}{1-3\theta_k}
    &=
    \frac{L+\frac14\ln L}{1-3L^{-1/4}}
    =(1+o(1))L.
\end{align*}
Thus, $C(\theta_k)=(1+o(1))\log k$, where the $o(1)$ term tends to zero as $k\to\infty$.

\paragraph{Non-asymptotic guarantees.}
Finally, if we are not interested in the asymptotic regime $k\to\infty$ and instead wish for a guarantee holding for every $k\ge1$, choosing $\theta=23/70$ immediately gives $C(\theta)\le6636\cdot \ln(k+1)$.
Consequently, the optimal online policy is $13272\cdot \ln(k+1)$-competitive.
Using a polynomial-time $(1.736+\epsilon)$-approximation
for weighted $k$-median gives a
$(23040+\epsilon)\ln(k+1)$-competitive policy for every fixed $\epsilon>0$. These constants have not been optimized.

%% file: proof.tex
\section{Rounding Offline Trajectories to Fixed Centers (\Cref{thm:main})}\label{sec:proof}

From now on, fix the metric space $\metric=(V,d)$, the request rates $\rates$, the number of
servers $k$, the horizon $T>0$ and the parameter $\theta\in (0,1/3)$. We write
$\mathrm P:=\mathrm P(\metric,\rates,k,T)$ for the average rate of the offline optimum and $\mathrm{M}:=\mathrm{M}(\metric,\rates,k)$ for the optimal rate-weighted $k$-median objective. We prove \Cref{thm:main}, namely that
\begin{equation}\label{eq:toshow}
   \mathrm{M} \le \bigg(\frac{192\ln(4/\theta)}{\theta^2} + \frac{\ln((k+1)/\theta)}{1-3\theta}\bigg)\cdot\mathrm{P}+\bigg(\frac{12n}{\theta}+\frac{3k\ln((k+1)/\theta)}{2(1-3\theta)}\bigg)\cdot \frac{\Delta}{T}.
\end{equation}

The main challenge is that the offline optimum chooses its movements with full knowledge of the realized request sequence, whereas the $k$-median objective must choose its centers in advance, using only the metric and the arrival rates. At a high level, our proof can be viewed as a \textit{rounding} of the offline optimum's time-averaged expected server allocations into fixed centers, while suffering only logarithmic losses in moving costs.

\subsection{Step 1: Capturing the offline optimal movement}

Our first step is to record where the offline servers spend their time on average and in expectation. For any realized instance $\instance\sim\mathcal D_T$, let $N_\instance(i,t)\in\{0,1\}$ indicate whether the offline optimum has a server on site $i\in V$ at time $t\in[0,T]$.\footnote{We assume distinct initial server locations and choose a lazy offline optimum, breaking ties deterministically. Laziness is without loss by the triangle inequality, and  also preserves distinctness of the server locations. Changing the initial configuration costs at most $k\operatorname{diam}(V)$, so the distinctness assumption is harmless for competitive guarantees up to an additive constant.} Independently of $\instance$, sample a uniformly random time $U\in[0,T]$. For each site $i\in V$, define
\[
    y_i
    :=
    \Pr_{\instance,U}\!\left[N_\instance(i,U)=1\right]
    =
    \frac{1}{T}\,
    \mathbb E_{\instance}
    \left[\int_0^T N_\instance(i,t)\,dt\right].
\]
In words, $y_i$ is the probability that site $i$ contains an offline server when we sample both the instance and the observation time. The resulting \textit{occupancy vector} $\boldsymbol{y}$ is deterministic, satisfies $y_i\in[0,1]$ for all $i\in V$, and has total mass $y(V)=k$, where $y(S):=\sum_{i\in S}y_i$.

For each site $i\in V$, define its \emph{occupancy radius} as
\[
    R_i:=\min\big\{r\ge 0:\ y(B(i,r))\ge 1-\theta\big\},
\]
where $B(i,r):=\{x\in V:d(i,x)\le r\}$ denotes all sites contained in the radius-$r$ ball centered at site $i$. Thus, $R_i$ is the smallest radius around $i$ containing at least $1-\theta$ offline servers on average. By minimality, the open ball of radius $R_i$ centered around $i$ has $y$-mass strictly less than $1-\theta$. Since the probability that this ball contains a server is at most its expected server count, we obtain that
\begin{equation}\label{eq:emptyness}
    \Pr_{\instance,U}\!\left[
        \sum_{x\in V: d(x,i)<R_i}N_\instance(x,U)=0
    \right]
    \ge \theta.
\end{equation}

This suggests a simple lower bound on the offline cost. Whenever a request arrives at $i$ and no server lies strictly within distance $R_i$, serving that request costs at least $R_i$. If a closer server exists, we don't charge the offline optimum. Thus, if the (open) ball $B(i,R_i)$ were to be empty with probability at least $\theta$ immediately before requests at $i$, multiplying by the request rate $\mu_i$ and summing over sites would give us the lower bound $\mathrm P\ge\theta\sum_{i\in V}\mu_iR_i$.

The difficulty is that our emptiness bound \eqref{eq:emptyness} holds at a uniformly sampled time, whereas we need it at request times. The offline optimum knows the future, so its server locations can be correlated with upcoming requests. Consequently, the time-averaged occupancy deficit in \eqref{eq:emptyness} does not directly imply the same deficit immediately before arrivals. The following technical lemma, proven in \Cref{sec:occupancy_radius}, turns this deficit into a weaker movement lower bound, accounting both for these correlations and for the possibility that nearby requests share the same server movement. 

\begin{lemma}[Occupancy-Radius Bound]\label{lemma:occupancy-radius}
    The occupancy radii $R_i$ satisfy
    \[
        \sum_{i\in V}\mu_i R_i
        \le
        \frac{32\ln(4/\theta)}{\theta^2}\,\mathrm P
        +\frac{2n\Delta}{\theta T}.
    \]
\end{lemma}

\subsection{Step 2: Greedy selection of occupancy radii}

We will now use these occupancy radii to greedily construct a preliminary set of centers $J\subseteq V$ that we eventually use to upper bound the weighted $k$-median objective. Process all the sites $i\in V$ in non-decreasing order of $R_i$, breaking ties arbitrarily. Starting with $J=\emptyset$, add $i$ to $J$ if no previously selected center $j\in J$ satisfies $d(i,j)\le 2R_i$. Thus, a site becomes a center unless a nearby site with no larger occupancy radius has already been selected. We use $m:=|J|$ to denote the number of qualifying centers. Since the occupancy vector $\boldsymbol{y}$ (and therefore the occupancy radii $R_i$) are deterministic, the same is true for the set $J$. Our construction is pictorially depicted in \Cref{fig:greedy}.

\input{figures/greedy_figure}

In the following, we record three simple properties of this construction that will be of use.

\begin{claim}[Properties of Qualifying Centers]\label{claim:properties}
The set $J\subseteq V$ satisfies:
\begin{enumerate}
    \item[(i)] Every site is close to a qualifying center: $d(i,J):=\min_{j\in J}d(i,j)\le 2R_i$ for all $i\in V$.
    \item[(ii)] Distinct qualifying centers are separated: $d(j,j')>2\max\{R_j,R_{j'}\}$ for all distinct $j,j'\in J$.
    \item[(iii)] The number of qualifying centers is bounded:  $m\le k/(1-\theta)$.
\end{enumerate}
\end{claim}

\begin{proof}
For (i), either $i$ is selected in $J$, in which case $d(i,J)=0$, or it is skipped because some previously selected center $j$ satisfies $d(i,j)\le 2R_i$. Since that center remains in $J$, we obtain $d(i,J)\le 2R_i$. For (ii), suppose without loss of generality that $j$ is considered before $j'$, so $R_j\le R_{j'}$. Since $j'$ is selected despite $j$ already being a center, the selection rule gives
\[
    d(j,j')>2R_{j'}=2\max\{R_j,R_{j'}\}.
\]

For (iii), first observe that the balls $\{B(j,R_j)\}_{j\in J}$ are pairwise disjoint. Indeed, if a site $x$ belonged to both $B(j,R_j)$ and $B(j',R_{j'})$, then
\[
    d(j,j')
    \le d(j,x)+d(x,j')
    \le R_j+R_{j'}
    \le 2\max\{R_j,R_{j'}\},
\]
contradicting (ii). Each of these disjoint balls has $y$-mass at least $1-\theta$ by definition of the occupancy radii, while the total $y$-mass is $k$. Therefore,
\[
    m(1-\theta)
    \le \sum_{j\in J}y(B(j,R_j))
    \le y(V)=k.
\]
\end{proof}

These properties explain the next step of our proof. Property (i) guarantees that the preliminary centers in $J$ have low weighted-median cost, in particular:
\[
    \sum_{i\in V}\mu_i d(i,J)
    \le 2\sum_{i\in V}\mu_iR_i.
\]
We distinguish between two cases:
\begin{itemize}
    \item If $m\le k$, we can add arbitrary centers until there are exactly $k$, which can only decrease this cost. Consequently, we will obtain 
    \[
        \mathrm M
        \le \sum_{i\in V}\mu_i d(i,J)\le 2\sum_{i\in V}\mu_iR_i,
    \]
    and \Cref{lemma:occupancy-radius} already gives the required bound, completing the proof.
    
    \item The remaining case is $m>k$: the preliminary set has low cost but contains too many centers. We must therefore drop $r:=m-k$ centers. Property (iii) directly bounds this excess by providing an upper bound on $m$. Our next task is to identify which centers to drop while controlling the resulting increase in weighted-median cost.
\end{itemize}

\subsection{Step 3: Dropping the excess centers}

We now assume $m>k$ and write $r:=m-k$ for the number of centers we must drop from $J$. Since $\theta<1/3<1/2$, property (iii) of \Cref{claim:properties} gives $m\le k/(1-\theta)<2k$, and hence 
\[2r=2(m-k)\le m.\] 
We may therefore choose a set $D\subseteq J$ of $2r$ centers (i.e. $|D|=2r$), from which we will drop exactly $r$. While we specify the set $D$ later, the intuition is that it contains the $2r$ centers in $J$ that will lead to the smallest increase in median-cost when \textit{individually} dropped from the set $J$.

Before we do that, we first address the difficulty of dropping several centers simultaneously: even if a center is cheap to drop individually, deleting its nearby alternatives may make the resulting cost much larger. We avoid this by ensuring that whenever a center $j\in D$ is dropped, at least one of its nearest neighbors $j'\in J$ will survive, either due to not being in $D$ or by not being dropped. A pictorial example is depicted in \Cref{fig:mst}.

\input{figures/mst_figure}

Formally, for each qualified center $j\in J$, write
\[
    \delta_j:=\min_{j'\in J\setminus\{j\}}d(j,j')
\]
for its distance to the nearest different qualified center. Let $\mathcal T$ be a minimum spanning tree on the sub-metric induced by $J$. Every center $j$ has an incident tree edge of length $\delta_j$\footnote{Otherwise, adding an edge from $j$ to one of its nearest neighbors creates a cycle whose original edge incident to $j$ has length strictly larger than $\delta_j$. Removing that edge would produce a spanning tree of smaller total weight, violating the minimality of the spanning tree.}. Properly color $\mathcal T$ red and blue. One color contains at least $r$ centers from $D$ since $D\subseteq J$ and $|D|=2r$; let $B\subseteq D$ be any $r$ centers of that color, and drop precisely those centers. Every tree neighbor of a dropped center has the opposite color and therefore survives. In particular, each $j\in B$ has a surviving center at distance $\delta_j$, so
\begin{equation}\label{eq:neighbor}
    d(j,J\setminus B)=\delta_j \quad\forall j\in B.
\end{equation}
The surviving set has exactly $m-r=k$ centers. In particular, $J\setminus B$ is a feasible solution for the weighted $k$-median problem.

Let $\pi(i)$ be a closest center in $J$ to site $i$,
breaking ties arbitrarily. By the triangle inequality,
we can reach a surviving center from $i$ by first going
to $\pi(i)$ and, if necessary (that is, if $\pi(i)\in B$), continuing to a surviving
neighbor of $\pi(i)$. Consequently, by the definition of $M$ as the optimal rate-weighted $k$-median objective, we have that
\begin{align}
    \mathrm M
    &\le \sum_{i\in V}\mu_i d(i,J\setminus B)\notag\\
    &\le \sum_{i\in V}\mu_i
        \bigl(d(i,J)+d(\pi(i),J\setminus B)\bigr)\notag\\
    &\le 2\sum_{i\in V}\mu_iR_i
        +\sum_{\substack{i\in V:\,\pi(i)\in B}}
            \mu_i\delta_{\pi(i)}. \label{eq:Mbound}
\end{align}
The first inequality uses $|J\setminus B|=k$. The second follows by the triangle inequality. The last
uses property (i) of \Cref{claim:properties}, together
with the fact that the second leg has length zero when
$\pi(i)$ survives and length $\delta_{\pi(i)}$ otherwise from \eqref{eq:neighbor}.

The first term is controlled by
\Cref{lemma:occupancy-radius}. The second measures the
additional cost caused by deleting $B$. To bound it,
observe that requests far from their original center in $J$ already had a large assignment cost. We can charge
their deletion cost to that existing cost, leaving only
a residual charge for nearby requests. Formally, if 
\[ w_j:=2\sum_{i\in V}\mu_i
        \left(\frac{\delta_j}{2}-d(i,j)\right)^+,\]
we have that:
\begin{align}
    \sum_{\substack{i\in V:\,\pi(i)\in B}}
        \mu_i\delta_{\pi(i)}
    &=\sum_{j\in B}
        \sum_{\substack{i\in V:\,\pi(i)=j}}
            \mu_i\delta_j\notag\\
    &\le
        2\sum_{j\in B}
        \sum_{\substack{i\in V:\,\pi(i)=j}}
            \mu_i d(i,j)
        +2\sum_{j\in B}
        \sum_{\substack{i\in V:\,\pi(i)=j}}
            \mu_i
            \left(\frac{\delta_j}{2}-d(i,j)\right)^+\notag\\
    &\le 2\sum_{i\in V}\mu_i d(i,J)
        +\sum_{j\in B}w_j, \label{eq:delta}
\end{align}
where the first inequality uses
\[
    \delta_j
    \le 2d(i,j)
       +2\left(\frac{\delta_j}{2}-d(i,j)\right)^+,
\]
and the last line extends the nonnegative sums to all
sites and uses $d(i,j)=d(i,J)$ for $j=\pi(i)$.

Intuitively, $w_j$ is the residual deletion charge from requests strictly within distance $\delta_j/2$ of $j$. Requests farther away require no residual charge: their entire deletion cost $\delta_j$ is covered by twice their original assignment cost. The advantage is that the remaining charges are supported on pairwise disjoint
open balls $B(j,\delta_j/2)$, as we will later see. This separation allows us to account for offline movement inside these balls without charging the same portion of a move to different balls.

Combining \eqref{eq:Mbound} and \eqref{eq:delta} with property (i) of
\Cref{claim:properties} gives
\begin{equation}\label{eq:Mfinal}
    \mathrm M
    \le 6\sum_{i\in V}\mu_iR_i+\sum_{j\in B}w_j
    \le 6\sum_{i\in V}\mu_iR_i+r\max_{j\in D}w_j 
\end{equation}
where the last inequality uses $B\subseteq D$ and $|B|=r$.
This bound holds for every choice of $D\subseteq J$ of size $2r$, with $B$ selected as above. We therefore choose $D$ to consist of the $2r$ centers with the smallest values of $w_j$, breaking ties arbitrarily. The following lemma, proved in \Cref{sec:drop_cost}, controls the remaining term.

\begin{lemma}[Cost of Dropping Centers]\label{lemma:dropping-cost}
    Suppose $m>k$. Let $r:=m-k$, and let $D\subseteq J$ consist of the $2r$ centers with the smallest values of $w_j$. Then
    \[
        r\max_{j\in D}w_j
        \le
        \frac{\ln((k+1)/\theta)}{1-3\theta}
        \left(\mathrm P+\frac{3k\Delta}{2T}\right).
    \]
\end{lemma}

Finally, combining \eqref{eq:Mfinal} with \Cref{lemma:dropping-cost} and
\Cref{lemma:occupancy-radius}, we obtain
\begin{align*}
    \mathrm M
    &\le
    \left(
        \frac{192\ln(4/\theta)}{\theta^2}
        +\frac{\ln((k+1)/\theta)}{1-3\theta}
    \right)\mathrm P +
    \frac{\Delta}{T}
    \left(
        \frac{12n}{\theta}
        +\frac{3k\ln((k+1)/\theta)}{2(1-3\theta)}
    \right),
\end{align*}
which proves \eqref{eq:toshow} and therefore \Cref{thm:main}, as desired.

%% file: figures/greedy_figure.tex
\begin{figure}[htbp]
    \centering
\begin{tikzpicture}[scale=1.05,line cap=round,line join=round]
    \definecolor{selectedblue}{HTML}{256A8A}
    \definecolor{candidategray}{HTML}{969DA4}
    \definecolor{highlightorange}{HTML}{B56727}
    \tikzset{
        selected ball/.style={draw=selectedblue,line width=0.9pt,
            fill=selectedblue,fill opacity=0.10},
        candidate ball/.style={draw=candidategray,line width=0.6pt,
            dash pattern=on 2.4pt off 1.8pt},
        highlighted ball/.style={draw=highlightorange,line width=0.85pt,
            dash pattern=on 3pt off 2pt},
        selected site/.style={circle,fill=selectedblue,inner sep=1.8pt},
        skipped site/.style={circle,draw=candidategray,fill=white,
            line width=0.7pt,inner sep=1.5pt},
        highlighted site/.style={circle,draw=highlightorange,fill=white,
            line width=0.85pt,inner sep=1.7pt},
        site label/.style={font=\small,inner sep=3pt}
    }

    \begin{scope}
        \node[font=\small\bfseries] at (0,2.40) {Candidate occupancy balls};
        \foreach \x in {-2,-1,1,2}
            \draw[candidate ball] (\x,0) circle[radius=1];
        \fill[highlightorange,fill opacity=0.05] (0,0.75) circle[radius=1.25];
        \draw[highlighted ball] (0,0.75) circle[radius=1.25];
        \foreach \x/\lab in {-2/1,-1/2,2/3,1/4}{
            \node[circle,fill=candidategray,inner sep=1.8pt] at (\x,0) {};
            \node[site label,anchor=north,text=black!65] at (\x,0) {$\lab$};
        }
        \node[highlighted site] at (0,0.75) {};
        \node[site label,anchor=south west,text=highlightorange] at (0,0.75) {$5$};
        \node[font=\small] at (0,-1.40) {$R_1=\cdots=R_4=1,\qquad R_5=5/4$};
    \end{scope}

    \begin{scope}[xshift=7.2cm]
        \node[font=\small\bfseries] at (0,2.40) {Greedy selection};
        \draw[selected ball] (-2,0) circle[radius=1];
        \draw[selected ball] (2,0) circle[radius=1];
        \fill[highlightorange,fill opacity=0.04] (0,0.75) circle[radius=1.25];
        \draw[highlighted ball] (0,0.75) circle[radius=1.25];
        \draw[highlightorange,densely dotted,line width=0.8pt]
            (0,0.75) -- node[midway,above,sloped,font=\small,
                fill=white,inner sep=1pt] {$<2R_5$} (-2,0);
        \foreach \x/\lab in {-2/1,2/3}{
            \node[selected site] at (\x,0) {};
            \node[site label,anchor=north,text=selectedblue] at (\x,0) {$\mathbf{\lab}$};
        }
        \foreach \x/\lab in {-1/2,1/4}{
            \node[skipped site] at (\x,0) {};
            \node[site label,anchor=north,text=black!60] at (\x,0) {$\lab$};
        }
        \node[highlighted site] at (0,0.75) {};
        \node[site label,anchor=south west,text=highlightorange] at (0,0.75) {$5$};
        \node[font=\small] at (0,-1.40) {keep $1,3$; skip $2,4,5$};
    \end{scope}
\end{tikzpicture}
    \caption{The left figure shows a metric space with $n=5$ sites and their corresponding distances and occupancy radii. Sites are ordered by non-decreasing $R_i$. The right figure shows the corresponding set of qualifying centers $J=\{1,3\}$. Centers $i\in\{2,4,5\}$ were skipped due to a center $j$ with $d(i,j)\le 2R_i$ already qualifying in a previous step.}
    \label{fig:greedy}
\end{figure}
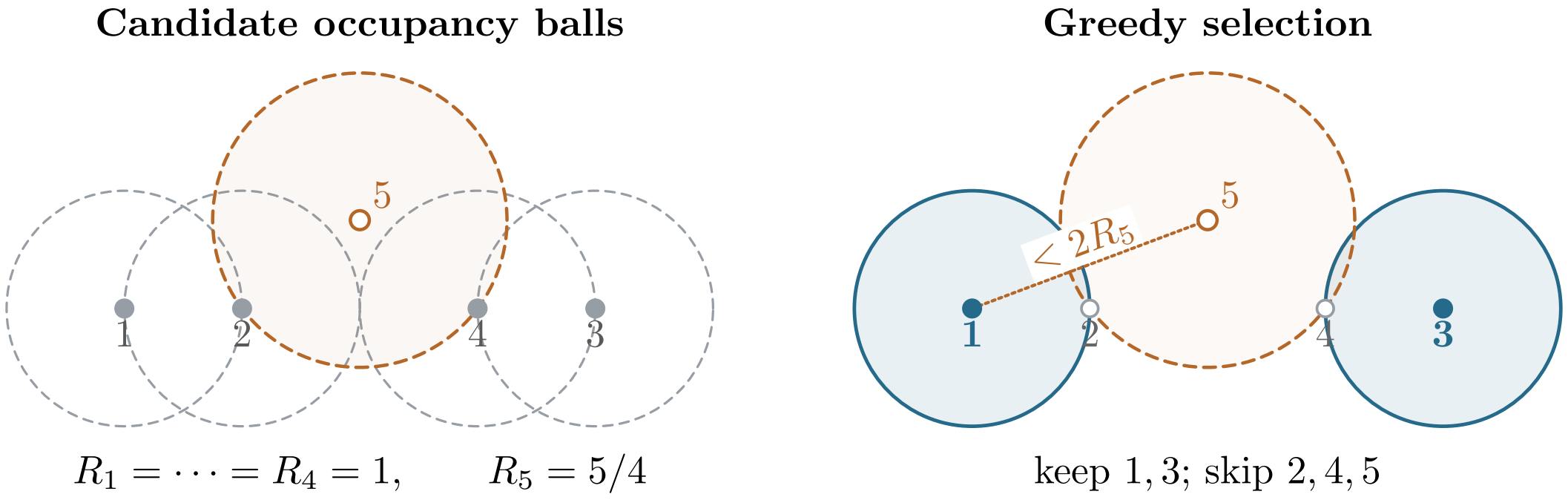

%% file: figures/mst_figure.tex
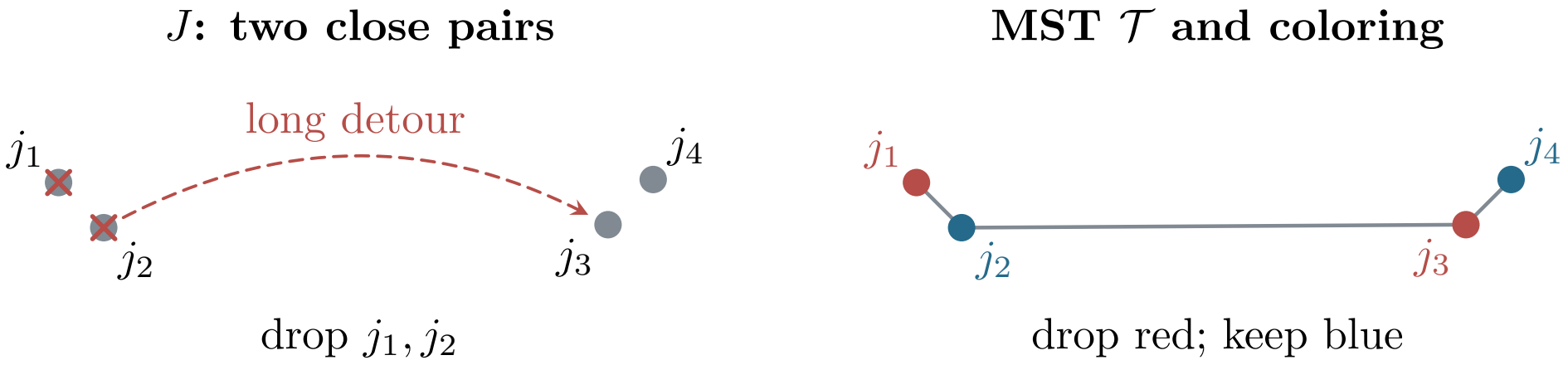
\begin{figure}[htbp]
    \centering
\begin{tikzpicture}[scale=1.2,line cap=round,line join=round]
    \definecolor{keepblue}{HTML}{256A8A}
    \definecolor{dropred}{HTML}{B64D48}
    \definecolor{neutralgray}{HTML}{818A92}
    \tikzset{
        center/.style={circle,inner sep=2.2pt},
        center label/.style={font=\small,inner sep=3pt},
        tree edge/.style={draw=neutralgray,line width=0.85pt}
    }

    \begin{scope}
        \node[font=\small\bfseries] at (0,1.20) {$J$: two close pairs};
        \coordinate (a1) at (-2,0.18);
        \coordinate (a2) at (-1.7,-0.12);
        \coordinate (a3) at (1.65,-0.10);
        \coordinate (a4) at (1.95,0.20);

        \draw[dropred,line width=0.7pt,densely dashed,->,>=stealth,
            shorten <=5pt,shorten >=5pt]
            (a2) to[bend left=27]
            node[midway,above,font=\small,text=dropred] {long detour} (a3);

        \foreach \p in {a1,a2,a3,a4}
            \node[center,fill=neutralgray] at (\p) {};
        \foreach \x/\y in {-2/0.18,-1.7/-0.12}{
            \draw[dropred,line width=1.05pt]
                ({\x-0.075},{\y-0.075}) -- ({\x+0.075},{\y+0.075});
            \draw[dropred,line width=1.05pt]
                ({\x-0.075},{\y+0.075}) -- ({\x+0.075},{\y-0.075});
        }
        \node[center label,anchor=south east] at (a1) {$j_1$};
        \node[center label,anchor=north west] at (a2) {$j_2$};
        \node[center label,anchor=north east] at (a3) {$j_3$};
        \node[center label,anchor=south west] at (a4) {$j_4$};
        \node[font=\small] at (0,-0.85) {drop $j_1,j_2$};
    \end{scope}

    \begin{scope}[xshift=5.7cm]
        \node[font=\small\bfseries] at (0,1.20) {MST $\mathcal T$ and coloring};
        \coordinate (b1) at (-2,0.18);
        \coordinate (b2) at (-1.7,-0.12);
        \coordinate (b3) at (1.65,-0.10);
        \coordinate (b4) at (1.95,0.20);
        \draw[tree edge] (b1) -- (b2) -- (b3) -- (b4);
        \foreach \p in {b1,b3}
            \node[center,fill=dropred] at (\p) {};
        \foreach \p in {b2,b4}
            \node[center,fill=keepblue] at (\p) {};
        \node[center label,anchor=south east,text=dropred] at (b1) {$j_1$};
        \node[center label,anchor=north west,text=keepblue] at (b2) {$j_2$};
        \node[center label,anchor=north east,text=dropred] at (b3) {$j_3$};
        \node[center label,anchor=south west,text=keepblue] at (b4) {$j_4$};
        \node[font=\small] at (0,-0.85) {drop red; keep blue};
    \end{scope}
\end{tikzpicture}
    \caption{Consider the set of qualifying centers $J=\{j_1,j_2,j_3,j_4\}$ with $|J|=4$ and let $r=2$. Dropping any individual center does not increase the median objective by a lot due to the existence of a nearby center that survives. However, dropping $\{j_1,j_2\}$ together can be catastrophic (left). Our approach is depicted on the right figure: construct a minimum spanning tree of $J$ and a proper coloring of the qualified centers. Some color is guaranteed to contain at least $r=2$ centers; dropping these ensures that the closest neighbor survives.}
    \label{fig:mst}
\end{figure}

%% file: drop_cost.tex
\section{Bounding the Loss from Dropping Centers (Proof of \Cref{lemma:dropping-cost})}\label{sec:drop_cost}

We now prove \Cref{lemma:dropping-cost}. For notational
convenience, let
\[
    W:=\max_{j\in D}w_j
    \qquad\text{and}\qquad
    a_j:=\frac{\delta_j}{2}\quad\text{for every }j\in J.
\]
Recall that we have defined
\[w_j:=2\sum_{i\in V}\mu_i\big(a_j - d(i,j)\big)^+\]
for the residual charge of a center $j\in J$, and our objective is to prove
\begin{equation}\label{eq:toshowcharge}
    rW\le \frac{\ln((k+1)/\theta)}{1-3\theta}
        \left(\mathrm P+\frac{3k\Delta}{2T}\right).
\end{equation}
If $W=0$, \eqref{eq:toshowcharge} is immediate, so assume $W>0$ from now on.

For a radius $s>0$, write
\[
    B^\circ(j,s):=\{i\in V:d(i,j)<s\}
\]
for the open ball of radius $s$ around $j$, and define
\[
    e_j(s):=
    \Pr_{\instance,U}\!\left[
        \sum_{i\in B^\circ(j,s)}N_\instance(i,U)=0
    \right].
\]
Here $\instance\sim\dist_T$ and, independently,
$U\sim\mathrm{Unif}[0,T]$. Thus, $e_j(s)$ is the probability
that the offline optimum has no server inside
$B^\circ(j,s)$ when we sample both the instance and the
observation time. In particular,
\[
    \sum_{j\in J\setminus D}e_j(a_j)
\]
is the expected number of empty balls among
$\{B^\circ(j,a_j):j\in J\setminus D\}$.

Our proof consists of two statements. First, the server
budget forces roughly $r$ of these balls to be empty
on average. The reason is that the $2r$ disjoint balls belonging to
$D$ already contain at least $2r(1-\theta)$ servers on
average. This leaves too few of the $k$ servers to keep
all the remaining $m-2r=k-r$ balls occupied. 

\begin{claim}\label{claim:drop-empty-balls}
    We have
    \[
        \sum_{j\in J\setminus D}e_j(a_j)
        \ge r(1-2\theta).
    \]
\end{claim}
\begin{proof}
    For any distinct centers $j,j'\in J$, the definition of
$\delta_j$ gives
\[
    a_j+a_{j'}
    =\frac{\delta_j+\delta_{j'}}{2}
    \le d(j,j').
\]
Consequently, the open balls $B^\circ(j,a_j)$ and
$B^\circ(j',a_{j'})$ are disjoint. Indeed, a point $x$
belonging to both would satisfy
\[
    d(j,j')
    \le d(j,x)+d(x,j')
    <a_j+a_{j'}
    \le d(j,j'),
\]
leading to a contradiction.

Next, property (ii) of \Cref{claim:properties} implies
$\delta_j>2R_j$, and hence $a_j>R_j$. Therefore,
\[
    B(j,R_j)\subseteq B^\circ(j,a_j),
\]
so the definition of the occupancy radius gives
\[
    y(B^\circ(j,a_j))
    \ge y(B(j,R_j))
    \ge 1-\theta.
\]

In particular, the $2r$ balls belonging to $D$ contain
at least $2r(1-\theta)$ servers on average. Since all
the balls are disjoint and the total $y$-mass is $k$,
the remaining balls can collectively contain at most
\[
    \sum_{j\in J\setminus D}y(B^\circ(j,a_j))
    \le k-\sum_{j\in D}y(B^\circ(j,a_j))
    \le k-2r(1-\theta)
\]
servers on average.

There are $|J\setminus D|=m-2r=k-r$ remaining balls.
Every occupied ball requires at least one server,
so their expected number of occupied balls is at most
their expected server count. Equivalently, for each $j$,
\[
    e_j(a_j)
    \ge 1-y(B^\circ(j,a_j)).
\]
Summing over the remaining centers, we obtain
\begin{align*}
    \sum_{j\in J\setminus D}e_j(a_j)
    &\ge |J\setminus D|
        -\sum_{j\in J\setminus D}y(B^\circ(j,a_j)) \ge (k-r)-\bigl(k-2r(1-\theta)\bigr) =r(1-2\theta),
\end{align*}
as desired.  
\end{proof}

The choice of $D$ makes this observation useful.
Since $D$ contains the $2r$ centers with the smallest
residual charges, every $j\in J\setminus D$ satisfies
$w_j\ge W$. Thus, while our construction drops $r$ centers
with charges at most $W$, the offline optimum must leave
roughly $r$ balls with charges at least $W$ empty on
average. This puts the same quantity $rW$ on both sides
of the comparison. What remains is to relate the
emptiness of these more expensive balls to offline
movement.

Crucially, emptiness alone does not force movement: the offline
optimum can leave a ball empty during a gap between
its requests. Its knowledge of the future allows it
to exploit precisely such gaps. However, long gaps
are rare. For a ball with total request rate $q>0$,
a \textit{fixed} interval of length $h/q$ contains no request
with probability $e^{-h}$. We use this observation to distinguish two ways in which a ball can accumulate empty time. Long empty
periods require long request-free intervals; accumulating
empty time through many short periods instead requires
repeated entries and exits. Applying this argument at
every inner radius and charging the crossings to
movement gives our second statement.

\begin{claim}\label{claim:drop-empty-movement}
    For every $h>0$, we have
    \[
        \sum_{j\in J\setminus D}e_j(a_j)
        \le
        ke^{-h}
        +\frac{h}{W}
        \left(\mathrm P+\frac{m\Delta}{T}\right).
    \]
\end{claim}

The first term accounts for emptiness explained by
long request-free intervals, summed over at most $k$
balls. The second accounts for emptiness that must
be paid for by server movement, with $m\Delta/T$
providing the correction for empty periods touching
the endpoints of the horizon. The factor $1/W$
reflects that every ball under consideration has
residual charge at least $W$.

We prove \Cref{claim:drop-empty-movement} in \Cref{sec:drop-empty-movement}. First, we show how they complete the proof of
\Cref{lemma:dropping-cost}.

\paragraph{Proof of \Cref{lemma:dropping-cost}.}
Increasing $h$ reduces the request-gap term exponentially,
but increases the coefficient of the movement term
linearly. We choose $h$ just large enough that the
request-gap term accounts for only a small part of
the emptiness forced by \Cref{claim:drop-empty-balls}.
Specifically, set
\[
    h:=\ln\frac{k+1}{\theta}.
\]
Since $r\ge1$, this choice gives
\[
    ke^{-h}
    =\frac{k\theta}{k+1}
    \le\theta
    \le r\theta.
\]
Combining \Cref{claim:drop-empty-balls} with
\Cref{claim:drop-empty-movement}, we obtain
\[
    r(1-2\theta)
    \le
    r\theta+\frac{h}{W}
    \left(\mathrm P+\frac{m\Delta}{T}\right)
    \;\;\Longrightarrow \;\;
    rW
    \le
    \frac{h}{1-3\theta}
    \left(\mathrm P+\frac{m\Delta}{T}\right).
\]
Finally, property (iii) of \Cref{claim:properties}
and $\theta<1/3$ give
\[
    m\le\frac{k}{1-\theta}\le\frac{3k}{2}.
\]
Substituting this bound and the definitions of $h$
and $W$, we conclude that
\[
    r\max_{j\in D}w_j
    \le
    \frac{\ln((k+1)/\theta)}{1-3\theta}
    \left(\mathrm P+\frac{3k\Delta}{2T}\right),
\]
and \eqref{eq:toshowcharge} holds as desired.

\subsection{Proof of \Cref{claim:drop-empty-movement}}\label{sec:drop-empty-movement}

For a ball to accumulate substantial empty time, it must
either become empty repeatedly or remain empty for long
stretches. The first possibility requires many server
crossings; the second requires long request-free intervals.
We first formalize this dichotomy for a fixed ball, and
then integrate over its radius to turn crossings into
movement distance.

\paragraph{Empty time requires crossings or long request gaps.}
Fix $h>0$. For $j\in J$ and $s\in(0,a_j]$, write
\[
    q_j(s):=\sum_{i\in B^\circ(j,s)}\mu_i
\]
for the request rate inside the ball, and let
$C_\instance(j,s)$ count the server moves with exactly
one endpoint inside it. Suppose $q_j(s)>0$, and set $\tau:=h/q_j(s)$. If the ball is empty at the sampled time $U$, one of the following must hold:
\begin{enumerate}
    \item \emph{Its current empty period began at most
    $\tau$ time units ago.}
    Each empty period requires an exit and an entry,
    except possibly at the two horizon endpoints.
    There are therefore at most
    $C_\instance(j,s)/2+1$ such periods.
    Their first $\tau$ time units occupy at most
    \[
        \tau\left(\frac{C_\instance(j,s)}{2}+1\right)
    \]
    units of time altogether. Since $U$ is uniform,
    the probability of this case is at most this
    quantity divided by $T$, averaged over $\instance$.

    \item \emph{Its current empty period began more than
    $\tau$ time units ago.}
    Then $U\ge\tau$, and there was no request in the
    ball during $(U-\tau,U]$.
    For every fixed $u\ge\tau$, this request-free event
    has probability
    \[
        e^{-q_j(s)\tau}=e^{-h}.
    \]
    Thus, the probability of this case is at most
    $e^{-h}$. We use the probability of a request-free
    window at a fixed time, without conditioning on
    the ball being empty or on OPT's decisions.
\end{enumerate}
For an initially empty ball, we regard its first empty
period as beginning at time $0$.
Combining the two cases gives
\[
    e_j(s)
    \le
    \frac{h}{q_j(s)T}
    \left(
        \frac{\mathbb E_\instance[C_\instance(j,s)]}{2}
        +1
    \right)
    +e^{-h}.
\]
Equivalently,
\begin{equation}\label{eq:drop-empty-crossings}
    q_j(s)\bigl(e_j(s)-e^{-h}\bigr)
    \le
    \frac{h}{2T}
    \left(\mathbb E_\instance[C_\instance(j,s)]+2\right).
\end{equation}
This inequality also holds trivially when $q_j(s)=0$.

\paragraph{Converting crossings into movement.}
Crossing a single boundary can be arbitrarily cheap.
To measure distance, we account for all the boundaries
a move crosses by integrating over $s\in(0,a_j]$.
This also recovers exactly the residual charge, since
\[
    w_j
    =2\sum_{i\in V}\mu_i(a_j-d(i,j))^+
    =2\int_0^{a_j}q_j(s)\,ds.
\]
Since an empty outer ball has every inner ball empty, we have
$e_j(s)\ge e_j(a_j)$ for $s\le a_j$.
Multiplying \eqref{eq:drop-empty-crossings} by $2$
and integrating therefore gives
\begin{equation}\label{eq:drop-integrated-crossings}
    w_j\bigl(e_j(a_j)-e^{-h}\bigr)
    \le
    \frac{h}{T}
    \left(
        \mathbb E_\instance\!\left[
            \int_0^{a_j}C_\instance(j,s)\,ds
        \right]
        +\delta_j
    \right),
\end{equation}
where $2a_j=\delta_j$.

The integrated crossing counts satisfy
\begin{equation}\label{eq:drop-crossing-budget}
    \sum_{j\in J}
        \mathbb E_\instance\!\left[
            \int_0^{a_j}C_\instance(j,s)\,ds
        \right]
    \le
    \mathbb E_\instance[\opt(\instance)]
    =T\mathrm P.
\end{equation}
Indeed, a move from $x$ to $x'$ contributes
\[
    \left|
        (a_j-d(j,x))^+-(a_j-d(j,x'))^+
    \right|
\]
to the integral for center $j$. Only outer balls
containing an endpoint can contribute, so there are
at most two, by disjointness. If there is only one,
its contribution is at most $d(x,x')$ by the triangle
inequality. If the endpoints lie in distinct balls
belonging to $j$ and $j'$, the combined contribution is
\[
    a_j-d(j,x)+a_{j'}-d(j',x')
    \le d(j,j')-d(j,x)-d(j',x')
    \le d(x,x'),
\]
using $a_j+a_{j'}\le d(j,j')$.
Thus, every move is charged at most its length,
proving \eqref{eq:drop-crossing-budget}.

\paragraph{Combining the bounds.}
For $j\in J\setminus D$, we have $w_j\ge W>0$.
Dividing \eqref{eq:drop-integrated-crossings} by $w_j$,
summing over these centers, and using
\eqref{eq:drop-crossing-budget}, we obtain
\begin{align*}
    \sum_{j\in J\setminus D}e_j(a_j)
    &\le
    |J\setminus D|e^{-h}
    +\frac{h}{TW}
        \left(T\mathrm P+\sum_{j\in J}\delta_j\right) \le
    ke^{-h}
    +\frac{h}{W}
        \left(\mathrm P+\frac{m\Delta}{T}\right).
\end{align*}
from $|J\setminus D|=k-r\le k$ and $\delta_j\le\Delta$, This proves the claim.

%% file: occupancy_radius.tex
\section{The Occupancy Radius Lemma (Proof of \Cref{lemma:occupancy-radius})}\label{sec:occupancy_radius}

Fix a realized instance $\instance$ and its lazy offline
optimal schedule. We call a request at site $i$ at time $t$
\emph{cheap} if its serving server lies within distance
$\theta R_i/16$ of $i$ immediately before $t$, and
\emph{expensive} otherwise. Let $X_i(\instance)$ be the
number of expensive requests at $i$. Every such request
requires a move of length at least $\theta R_i/16$, so
\begin{equation}\label{eq:occ-cost-expensive}
    T\mathrm P
    =\mathbb E_\instance[\opt(\instance)]
    \ge
    \frac{\theta}{16}
    \sum_{i\in V}R_i\,\mathbb E_\instance[X_i(\instance)].
\end{equation}
Our task is therefore to show that the total radius-weighted
number of expensive requests cannot be too small.

\paragraph{Assigning weights to requests.}
We will assign each request a weight that measures how
much nearby waiting cheap service would require. The
weights are capped so that expensive requests can pay
for their weights through their serving moves.

Set $L:=\ln(4/\theta)$. For each site with $\mu_iR_i>0$, let
\[
    q_i:=\sum_{j\in B(i,\theta R_i/4)}\mu_j
\]
be the total request rate in its surrounding neighborhood of radius $\theta R_i/4$.
For a request $(i,t)$ in instance $\instance$, let
$\sigma_\instance(i,t)$ be the preceding request time
anywhere in this neighborhood, or $0$ if there was none.
Define
\[
    \ell_\instance(i,t)
    :=
    \min\left\{t-\sigma_\instance(i,t),\,\frac{L}{q_i}\right\},
    \qquad
    W_\instance(i,t):=R_iq_i\ell_\instance(i,t).
\]
Requests at sites with $\mu_iR_i=0$ receive weight zero.
The length $\ell_\instance(i,t)$ measures how far we
look backward from the request. Multiplication by $q_i$
compensates for the typical nearby waiting time $1/q_i$.
Once the occupancy radii are fixed, the weights depend
only on the realized arrivals.

Let $\mathcal W_\instance^{\mathrm{cheap}}$ and
$\mathcal W_\instance^{\mathrm{exp}}$ be the total weights
of cheap and expensive requests, respectively, and write
$\mathcal W_\instance$ for their sum.
Since $W_\instance(i,t)\le LR_i$ for every request,
\begin{equation}\label{eq:occ-expensive-weight}
    \mathcal W_\instance^{\mathrm{exp}}
    \le L\sum_{i\in V}R_iX_i(\instance).
\end{equation}
Combining this with \eqref{eq:occ-cost-expensive} gives
\begin{equation}\label{eq:occ-cost-weight}
    T\mathrm P
    \ge
    \frac{\theta}{16L}\,
    \mathbb E_\instance[\mathcal W_\instance^{\mathrm{exp}}].
\end{equation}
Thus, it suffices to prove
\begin{equation}\label{eq:occ-expensive-target}
    \mathbb E_\instance[\mathcal W_\instance^{\mathrm{exp}}]
    \ge
    \frac{\theta}{2}\,T\sum_{i\in V}\mu_iR_i-n\Delta.
\end{equation}
We do so by showing that the requests generate more
weight than OPT's nearby occupancy can cover cheaply.

\paragraph{Cheap service requires nearby waiting.}
Consider a cheap request at $(i,t)$, and let $x$ be its
serving server's location immediately before $t$.
This server must have stayed at $x$ throughout
$(\sigma_\instance(i,t),t)$. Indeed, a lazy schedule
moves a server only to a requested site, and there
were no requests within distance $\theta R_i/4$ of
$i$ during this interval by definition of $\sigma_\instance(i,t)$.

In particular, the server stayed within distance
$\theta R_i/16$ of $i$ throughout the shorter window
\[
    (t-\ell_\instance(i,t),t).
\]
We can therefore charge the request's weight continuously
to this waiting server, at rate $R_iq_i$ throughout
the window.

\paragraph{A server cannot pay for overlapping windows.}
To bound the total weight paid through waiting, we first
check that the same server's time is not charged repeatedly.
Observe that
\[
    |R_i-R_j|\le d(i,j),
\]
since $B(j,R_j)\subseteq B(i,R_j+d(i,j))$ implies
$R_i\le R_j+d(i,j)$, and the reverse inequality follows
by symmetry. Suppose two cheap-request windows overlap and use the
same waiting server. Its fixed location must be within
$\theta R_i/16$ of $i$ and $\theta R_j/16$ of $j$, so
\[
    d(i,j)
    \le\frac{\theta}{16}(R_i+R_j)
    \le\frac{\theta}{16}\bigl(2R_j+d(i,j)\bigr).
\]
Rearranging, and using $\theta<1$, gives
$d(i,j)\le\theta R_j/4$. Symmetrically,
$d(i,j)\le\theta R_i/4$.
Thus, the earlier request belongs to the neighborhood
used to define the later request's window. The later
window must start at or after the earlier request,
contradicting their overlap. Consequently, at any time, distinct active cheap-request
windows have distinct paying servers.

\paragraph{The occupancy deficit limits cheap weight.}
For a cheap request at $i$, distribute its charge rate
$R_iq_i$ among the nearby sites $j$ with
$d(i,j)\le\theta R_i/4$, assigning rate $\mu_jR_i$ to
each such $j$. These rates sum to $R_iq_i$, as required.

This redistribution lets us compare the charges with
the occupancy bounds at those sites. Indeed,
\[
    R_j\ge R_i-d(i,j)\ge(1-\theta/4)R_i.
\]
Moreover, the waiting server at $x$ satisfies
\[
    d(j,x)
    \le d(j,i)+d(i,x)
    \le\frac{5\theta}{16}R_i
    <(1-\theta/4)R_i
    \le R_j.
\]
Thus, every charge assigned to $j$ is supported by a
server strictly inside $B(j,R_j)$, and its rate is at most
\[
    \mu_jR_i\le\frac{\mu_jR_j}{1-\theta/4}.
\]
Since different active windows have different paying
servers, integrating over time and taking expectations
gives
\begin{align}
    \mathbb E_\instance[\mathcal W_\instance^{\mathrm{cheap}}]
    &\le
    \frac{T}{1-\theta/4}
    \sum_{j\in V}\mu_jR_j\,y(B^\circ(j,R_j))
    \notag\\
    &\le
    \frac{1-\theta}{1-\theta/4}\,
        T\sum_{j\in V}\mu_jR_j
    \notag\\
    &\le
    \left(1-\frac{3\theta}{4}\right)
        T\sum_{j\in V}\mu_jR_j.
    \label{eq:occ-cheap-weight}
\end{align}
The second inequality uses the defining occupancy
deficit inside each open radius-$R_j$ ball; terms with
$R_j=0$ vanish. The last follows from
\[
    \frac{1-\theta}{1-\theta/4}
    =1-\frac{3\theta/4}{1-\theta/4}
    \le1-\frac{3\theta}{4}.
\]
This bounds the weight OPT can serve cheaply, regardless
of how it correlates its movements with future requests.

\paragraph{The requests generate more weight than occupancy can cover.}
We now use the Poisson arrivals to calculate the total
expected weight. Fix a site $i$ with $\mu_iR_i>0$ and
a deterministic time $u\in[0,T]$.
Up to interval endpoints, $u$ belongs to a window ending
at $i$ exactly when the next request in its surrounding
neighborhood occurs at $i$ and arrives within
$\min\{T-u,L/q_i\}$ time units.

The neighborhood's request process has rate $q_i$,
and its next request is at $i$ with probability
$\mu_i/q_i$, independently of its waiting time.
Thus, the probability of this event is
\[
    \frac{\mu_i}{q_i}
    \left(1-e^{-q_i\min\{T-u,L/q_i\}}\right).
\]
For a fixed site $i$, at most one of its windows
contains $u$, and its weight accumulates at rate
$R_iq_i$. Integrating over $u$ and summing over sites,
we obtain
\[
    \mathbb E_\instance[\mathcal W_\instance]
    =
    \sum_{i:\,\mu_iR_i>0}
    \mu_iR_i\int_0^T
        \left(1-e^{-q_i\min\{T-u,L/q_i\}}\right)\,du.
\]
This calculation uses fixed observation times and
does not condition on OPT's configuration or on
whether a request is cheap.

Away from the horizon, the integrand equals
$1-e^{-L}=1-\theta/4$. The loss relative to
$(1-\theta/4)T\mu_iR_i$ for a site $i$ is
\[
    \mu_iR_i
    \int_0^{\min\{T,L/q_i\}}
        \left(e^{-q_iv}-e^{-L}\right)\,dv
    \le\frac{\mu_iR_i}{q_i}
    \le R_i
    \le\Delta,
\]
where we used the substitution $v=T-u$.
Consequently,
\begin{equation}\label{eq:occ-total-weight}
    \mathbb E_\instance[\mathcal W_\instance]
    \ge
    \left(1-\frac{\theta}{4}\right)
        T\sum_{i\in V}\mu_iR_i-n\Delta.
\end{equation}

\paragraph{The remaining weight forces expensive requests.}
Subtracting \eqref{eq:occ-cheap-weight} from
\eqref{eq:occ-total-weight} yields
\[
    \mathbb E_\instance[\mathcal W_\instance^{\mathrm{exp}}]
    \ge
    \frac{\theta}{2}\,T\sum_{i\in V}\mu_iR_i-n\Delta,
\]
which is precisely \eqref{eq:occ-expensive-target}.
Returning to OPT's movement bound
\eqref{eq:occ-cost-weight}, we conclude that
\[
    T\mathrm P
    \ge
    \frac{\theta}{16L}
    \left(
        \frac{\theta}{2}\,T\sum_{i\in V}\mu_iR_i-n\Delta
    \right).
\]
Rearranging and substituting $L=\ln(4/\theta)$ proves
\[
    \sum_{i\in V}\mu_iR_i
    \le
    \frac{32\ln(4/\theta)}{\theta^2}\,\mathrm P
    +\frac{2n\Delta}{\theta T},
\]
as desired.

%% file: further_related.tex
\section{Further Related Work}\label{sec:further-related}

Stochastic $k$-server has been studied under several request models.
For known i.i.d.\ requests, \citet{CogillLall2006} give a decentralized
policy based on weighted $k$-median representatives whose cost is within
a factor of two of the best online policy. \citet{AnagnostopoulosEtAl2010}
study the stationary behavior of nearest-server greedy policies on a circle.
Allowing independent requests from distributions that vary over time,
\citet{DehghaniEtAl2017} obtain approximations to the best online policy,
including a factor of three on lines and circles and $O(\log n)$ on general
metrics. \citet{AdigaEtAl2018} instead study requests presented
in random order and develop policies based on estimating frequencies and
constructing median-based service regions. Our focus is a known, static
distribution and a competitive ratio against the clairvoyant offline optimum
that depends only on $k$.

Paging, the uniform-metric special case, has a long history of stochastic
analysis, beginning with probabilistic replacement models such as those of
\citet{AhoEtAl1971}. The classical harmonic lower bound already
holds under uniform i.i.d.\ requests~\citep{FiatEtAl1991}.
For Markov and more general distributional requests, several works obtain
constant-factor approximations to the best online policy
\citep{KarlinEtAl2000,LundEtAl1999,PabbarajuVakilian2025}.
More recently, \citet{KumarEtAl2026} give distribution-dependent
bounds against offline OPT for i.i.d.\ paging, refining the worst-case
logarithmic guarantee. In weighted caching, logarithmic competitiveness is
possible even for adversarial requests~\citep{BansalBuchbinderNaor2012},
while \citet{ChawlaChristou2026} obtain constant competitiveness under
stochastic requests with perfect predictions of next-request times.

Metrical task systems generalize movement problems by charging both movement
between states and a request-dependent service cost~\citep{BorodinLinialSaks1992}.
\citet{CoesterTudose2026} study stochastic task systems with i.i.d.\ and
Markov requests, giving algorithms whose average cost approaches that of
the best online policy. Their benchmark differs from ours; moreover,
representing $k$-server as a task system requires a state for each server
configuration, so bounds in the number of states do not directly yield
guarantees depending only on $k$.

Our algorithm also connects to the approximation literature for weighted
metric $k$-median. The first constant-factor approximation is due to
\citet{CharikarEtAl2002}; subsequent improvements use primal--dual methods,
dual fitting, and local search
\citep{JainVazirani2001,JainEtAl2003,AryaEtAl2004}.
\citet{LiSvensson2016} break the factor-three barrier using
pseudo-approximations with a bounded number of extra centers, followed by
improved rounding guarantees~\citep{ByrkaEtAl2017,GowdaEtAl2023}.
Recent progress includes a $(2+\varepsilon)$-approximation
\citep{CohenAddadGLSS2025}, a $1.95$-approximation
\citep{BuhaiEtAl2026GeneralBids,BuhaiEtAl2026StableInstances}, and a claimed
$(1+2/e+\varepsilon)$-approximation~\citep{OpenAIKMedian2026}.
Our comparison turns approximations for the demand-weighted median objective
into competitive guarantees for stochastic server movement.